%% file: main.tex
\documentclass[sigconf, nonacm]{acmart}
\AtBeginDocument{%
  }

\setcopyright{acmlicensed}
\copyrightyear{2018}
\acmYear{2018}
\acmDOI{XXXXXXX.XXXXXXX}
\acmConference[FinDS @ SIGMOD 2026]{Workshop on Data Management for the Modern Financial Systems (FinDS)}{June 2026}{India}

\acmISBN{978-1-4503-XXXX-X/2018/06}

\usepackage{algorithm}
\usepackage{algorithmic}
\usepackage{todonotes}
\usepackage{enumitem}

\usepackage{listings}
\usepackage{xcolor}
\lstdefinelanguage{GraphQL}{
  morekeywords={query,mutation,subscription,type,fragment,on,input,enum,interface,union,scalar},
  sensitive=true,
  morecomment=[l]{\#},
  morestring=[b]",
}

\begin{document}


\title{FinOps over Heterogeneous Systems: Enabling Agentic Workflows via GraphQL}






\author{Ngoc Phuoc An Vo}
\email{ngoc.phuoc.an.vo@ibm.com}
\affiliation{%
  \institution{IBM Research}
  \city{Yorktown Heights}
  \country{US}
}

\author{Manish Kesarwani}
\email{manishkesarwani@in.ibm.com}
\affiliation{%
  \institution{IBM Research}
  \city{Bangalore}
  \country{India}
}

\author{Ruchi Mahindru}
\email{rmahindr@us.ibm.com}
\affiliation{%
  \institution{IBM Research}
  \city{Yorktown Heights}
  \country{US}
}

\author{Chandrasekhar Narayanaswami}
\email{chandras@us.ibm.com}
\affiliation{%
  \institution{IBM Research}
  \city{Yorktown Heights}
  \country{US}
}

\input{Sections/abstract}

\maketitle

\input{Sections/intro}

\input{Sections/related_works}

\input{Sections/graphql}

\input{Sections/finops_agent}

\input{Sections/experiments_evaluation}

\input{Sections/conclusion}

\bibliographystyle{ACM-Reference-Format}
\bibliography{ref}

\newpage
\appendix

\section{Sample GraphQL Schema}
\label{appendix:gqlschema}
\begin{lstlisting}[language=GraphQL, caption={Unified GraphQL Schema for FinOps Agent}]
# Turbonomic Endpoints
type Entity {
  id: Int!
  name: String!
  cost: Float
}

type Action {
  id: ID!
  actionType: String
  category: String
  severity: String
  risk: String
  target: String
  costImpact: Float
  businessCriticality: String
}

type Query {
  # Application Discovery
  get_applications_names: [String]
  get_entities(application_name:String!): [Entity]
  # Optimization Recommendations
  get_actions(entity_name: String): [Action]
}

# Apptio Endpoints
type SpendingAnomaly {
  id: ID!
  application: String
  anomalyType: String
  anomalyValue: Float
}

type CommitmentRecommendation {
  id: ID!
  service: String
  currentCoverage: Float
  recommendedCommitment: Float
}

type RightsizingRecommendation {
  id: ID!
  resource: String
  currentUtilization: Float
  recommendedSize: String
}

extend type Query {
  # Financial Analysis
  get_spending_anomaly_events(app_name: String): [SpendingAnomaly]
  get_commitment_recommendations: [CommitmentRecommendation]
  # Optimization Recommendations
  get_rightsizing_recommendations(app_name: String): [RightsizingRecommendation]
}
\end{lstlisting}

\end{document}

%% file: Sections/abstract.tex
\begin{abstract}
FinOps (Finance + Operations) involves analyzing and optimizing cloud infrastructure costs using data that is distributed across multiple heterogeneous systems, including cloud providers, observability platforms, and financial tools. These sources differ in schema, access patterns, and semantics, making it challenging to perform unified analysis and derive actionable insights.

In this paper, we present a FinOps agent designed to operate over such heterogeneous data environments. Our approach integrates a GraphQL-based abstraction layer to unify access across data sources, enabling structured and consistent data retrieval. On top of this unified interface, we leverage large language models to translate natural language queries into executable GraphQL queries and to orchestrate multi-step analysis workflows.

We demonstrate how this combination allows users to perform complex cost analysis and optimization tasks through natural language interactions, while maintaining alignment with the underlying data schemas. We further evaluate the system across multiple models and scenarios, focusing on the correctness of query generation, execution reliability, and the quality of derived insights.

Our results highlight both the effectiveness and the limitations of agentic approaches in real-world FinOps settings, emphasizing the importance of schema grounding and structured data access in improving reliability.
\end{abstract}

%% file: Sections/intro.tex
\section{Introduction}

Cloud infrastructure has become central to modern enterprises, offering flexibility in deployment and dynamic scaling. However, this flexibility, combined with complex and evolving pricing models from cloud providers, has significantly increased the complexity of managing IT costs. This has led to the emergence of FinOps (Finance + Operations) \cite{finops_framework}, a practice focused on maximizing business value from cloud investments through continuous monitoring, analysis, and optimization.

In practice, FinOps relies on data from multiple systems, including cloud providers, observability platforms, and financial management tools. For example, platforms such as Turbonomic \cite{IBMTurbonomic} provide insights into resource utilization and optimization actions, while tools such as Apptio \cite{IBMApptio} capture spending anomalies and financial metrics. These systems operate independently and expose data through different schemas, taxonomies, and access interfaces, resulting in fragmented and heterogeneous data landscapes.

Performing FinOps tasks such as identifying cost anomalies, understanding utilization patterns, or recommending optimization actions requires combining information across these disparate sources. This involves reconciling differences in entity representations, aligning semantics across systems, and issuing multiple queries across APIs. Existing solutions typically rely on dashboards, manual workflows, or ad-hoc scripts, which limit flexibility and make multi-step or exploratory analysis difficult, particularly in time-sensitive scenarios.

Recent advances in large language models (LLMs) enable more natural interaction with data systems through natural language interfaces, creating opportunities for supporting complex analytical workflows. However, directly applying LLMs in such environments introduces challenges related to correctness, consistency, and alignment with underlying data schemas, especially when operating over heterogeneous data sources.

\begin{figure}[h]
    \centering
    \includegraphics[width=\linewidth]{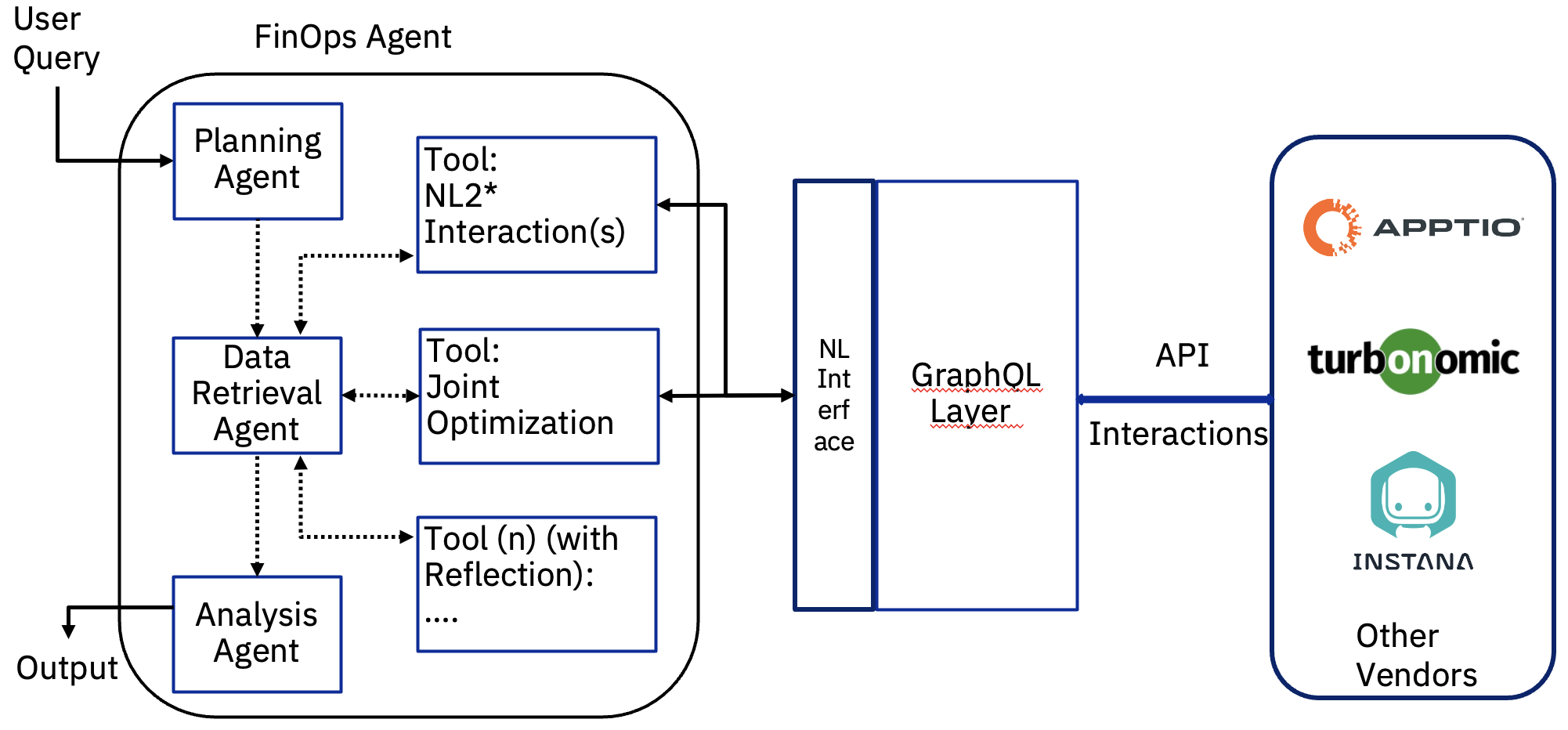}
    \caption{FinOps Agent Architecture}
    \label{fig:finops_design1}
\end{figure}

To address these challenges, we present a FinOps agent designed to support cost analysis and optimization across multiple systems. As shown in Figure~\ref{fig:finops_design1}, our approach combines a GraphQL-based abstraction layer with LLM-driven query generation and execution. The GraphQL layer provides a unified, schema-driven interface over heterogeneous data sources such as Turbonomic and Apptio, enabling structured and consistent data access. On top of this, the agent translates natural language queries into executable GraphQL queries and orchestrates multi-step analysis tasks.

This design allows users to interact with complex FinOps data using natural language while maintaining a structured connection to the underlying data sources. By grounding query generation in the unified schema, the approach improves reliability compared to unstructured query generation and enables systematic access to distributed data.

We evaluate the proposed system across multiple scenarios and models, focusing on the correctness of query generation, execution reliability, and the quality of resulting analyses. Our findings highlight both the effectiveness and the limitations of agentic approaches in FinOps, emphasizing the importance of structured data interfaces for improving robustness.

\paragraph{\textit{Our Contributions}}
In this paper, we present a FinOps agent for a representative use case in IT infrastructure cost analysis and optimization. Our contributions are as follows:
\begin{itemize}
    \item We design a unified schema over heterogeneous data sources using GraphQL, enabling consistent and structured access to FinOps data.
    
    \item We develop an NL2GraphQL (Natural Language to GraphQL) layer that translates user queries into executable GraphQL queries over the unified schema.
    
    \item We build a multi-agent FinOps system with tool-calling capabilities for data retrieval, consolidation, and optimization recommendation.
    
    \item We propose a set of evaluation metrics and assess the system across multiple open-source and closed-source LLMs, focusing on query correctness, execution reliability, and quality of recommendations.
\end{itemize}

%% file: Sections/related_works.tex
\section{Background and Related Work}

\paragraph{\textit{GraphQL and its Usage}}
GraphQL \cite{graphqlspecs} is a query language and runtime for APIs designed to address limitations of RESTful systems, particularly over-fetching and under-fetching. By allowing clients to specify exactly the required data in a single request, it improves data retrieval efficiency and reduces client–server interactions. Since its open-sourcing in 2015, GraphQL has seen widespread adoption. Prior work demonstrates benefits such as reduced payload size and improved query formulation \cite{brito2019migrating, brito2020rest, seabra2019rest, mikula2020comparison}. More recent studies explore testing methodologies \cite{belhadi2024random}, ecosystem analyses \cite{mera2023graphql}, and its role in integrating heterogeneous data sources \cite{li2024ontology}, making it well-suited for unified access across multiple systems.

\paragraph{\textit{FinOps Agents}}
Research on FinOps agents has evolved from rule-based automation to learning-driven and LLM-based systems. Early approaches automated tasks such as anomaly detection and resource tracking \cite{burke2024improving, solanke2021cloud, deochake2024abacus}, but relied on predefined rules and required human intervention. Subsequent work introduced predictive capabilities using reinforcement learning and time-series forecasting \cite{nawrocki2024finops, chen2024multivariate}, though these approaches often degrade under dynamic workloads \cite{anderson2024limitations}. More recently, LLM-based systems enable natural language interaction with FinOps workflows \cite{wang2024llmfinops, kim2024conversational}, but suffer from issues such as hallucinations, numerical reasoning errors, and inconsistent execution. Studies of real-world deployments further highlight challenges including integration complexity, governance constraints, and poor handling of edge cases \cite{johnson2024production, davis2024lessons}, indicating that reliability remains a key limitation.

\paragraph{\textit{Positioning of Our Work}}
Our work builds on these directions by combining structured data access with agentic execution. Unlike prior approaches that treat automation, prediction, and natural language interaction in isolation, we integrate these capabilities through a GraphQL-based abstraction over heterogeneous data sources. This enables unified query-driven access while supporting natural language-driven analysis and multi-step workflows, addressing challenges related to data fragmentation, schema heterogeneity, and execution reliability in practical FinOps settings.

%% file: Sections/graphql.tex
\section{GraphQL for FinOps Agent}

Our FinOps agent uses GraphQL as the structured access layer over the underlying vendor systems. Rather than interacting directly with multiple APIs or relational data sources, the agent issues queries against a unified GraphQL schema that abstracts the relevant entities, metrics, and optimization signals exposed by platforms such as Turbonomic \cite{IBMTurbonomic} and Apptio \cite{IBMApptio}. This schema-driven interface provides a consistent view of the underlying data and serves as the basis for both data retrieval and query generation.

A key advantage of this design is that the GraphQL schema is not only an access abstraction but also a source of structured knowledge for the agent. Through schema introspection \cite{graphql_introspection}, the agent obtains typed information about available fields, arguments, and relationships, which it uses to compose executable queries in a constrained and systematic manner. This is particularly important for natural-language-driven workflows, where the correctness of query generation depends on maintaining close alignment with the underlying schema. In this sense, our design follows the broader direction of recent NL2GraphQL approaches~\cite{kesarwani2024graphql, gupta2025schema, sonthalia2025robust}, which show that schema-aware representations improve the reliability of LLM-based query generation.

\subsection{Building a Unified GraphQL Schema}

The unified GraphQL schema serves as the primary access layer for the FinOps agent. Although the underlying platforms maintain independent data models, their integration is handled through GraphQL resolvers \cite{graphql_resolver}. These resolvers perform entity reconciliation and field normalization so that semantically related concepts across systems are exposed through a coherent interface. As a result, the agent operates over a single schema, while cross-system resolution is handled transparently at runtime.

\paragraph{\textit{Schema Definition}}
The deployed schema exposes a set of query endpoints corresponding to the agent’s data retrieval tools. A sample GraphQL schema is shown in Appendix~\ref{appendix:gqlschema}.

\paragraph{\textit{Resolver Abstraction}}
Each GraphQL endpoint maps to one or more vendor-specific APIs or underlying data sources. The resolver layer is responsible for field mapping across systems, normalization of shared dimensions such as application or business unit, and response merging and deduplication before returning results.

\paragraph{\textit{Agent Integration}}
At runtime, the agent invokes these GraphQL endpoints as part of its reasoning process. For example, for a query such as ``List cost anomalies for applications with pending rightsizing actions,'' the agent generates a federated query over the unified schema and retrieves the required information without explicit source-level orchestration. This allows the higher-level reasoning process to remain independent of vendor-specific interfaces.

\subsection{NL2GraphQL Query Operations}

On top of the unified schema, we implement an NL2GraphQL layer that converts natural language requests into executable GraphQL queries. Instead of relying on fixed templates, the agent dynamically composes queries using LLM-based reasoning over the schema and tool metadata, including function names, arguments, and descriptions. For example, the agent learns that \texttt{get\_spending\_anomaly\_events} retrieves anomaly data, while \texttt{get\_actions} retrieves optimization recommendations, as defined in the unified GraphQL schema (Appendix~\ref{appendix:gqlschema}).

We adopt a ReAct-style framework~\cite{yao2022react}, where the agent iteratively alternates between reasoning, action selection, and observation. When data access is required, the action output is an executable GraphQL query grounded in the unified schema.

\paragraph{\textit{Dynamic Query Composition}}
To improve query accuracy, we use few-shot prompting and in-context learning. The model is provided with examples mapping natural language requests to GraphQL queries, enabling schema-constrained generation. We further employ dynamic selection of in-context examples based on similarity to the current query, following prior work in NL2GraphQL~\cite{kesarwani2024graphql, gupta2025schema}.

\paragraph{\textit{Validation and Error Correction}}
The schema-aware nature of GraphQL enables validation prior to execution. Generated queries are checked against the schema, and invalid queries trigger self-correction within the ReAct loop. The agent observes execution errors, updates its reasoning state, and regenerates queries. This process improves robustness and ensures schema conformity.

Overall, the NL2GraphQL layer forms the bridge between natural language interaction and structured data access, enabling the agent to issue precise queries over the unified FinOps schema.

%% file: Sections/finops_agent.tex
\section{FinOps Agent for IT Infrastructure and Cost Optimization}

\subsection{The Use-case}

FinOps workflows span multiple levels of decision-making complexity. At one end, practitioners perform interactive exploration through natural language queries, iteratively refining their understanding beyond static dashboards. At the other end, they require proactive and strategic analysis, including anomaly detection and long-range optimization under budget and performance constraints.


In this work, we focus on \textit{long-range planning} scenarios, as they subsume both exploratory and proactive capabilities while introducing additional challenges due to multi-step reasoning and cross-system dependencies.
As a representative example, we consider the following practitioner query:

\begin{center}
\fbox{
\parbox{0.9\linewidth}{
\textit{Review pending resource and cost optimization recommendations to accommodate a new product launch within existing budget constraints.}
}
}
\end{center}

Answering this query requires navigating a complex decision space spanning multiple analytical dimensions, including resource efficiency, cost anomalies, and financial commitments. Each dimension expands into dependent sub-tasks, where subsequent analysis depends on intermediate findings.

For example, identifying over-provisioned resources requires analyzing workload patterns and estimating performance impact under revised configurations. Similarly, cost anomalies must be correlated with application behavior to distinguish legitimate growth from inefficiencies. These interdependent steps create a combinatorial decision space that is difficult to handle through static workflows or rule-based systems. This motivates the need for an agentic approach capable of dynamically planning, retrieving, and analyzing information while adapting to intermediate results.

\subsection{System Architecture}


To address the above challenges, we design a FinOps agent that combines structured data access with LLM-driven planning and reasoning. As shown in Figure~\ref{fig:finops_design1}, the system follows a multi-agent architecture, where specialized components collaborate to execute complex analytical workflows.

At a high level, the system consists of two layers. The \textit{data access layer} provides a unified interface over underlying systems through a GraphQL-based schema, enabling consistent and structured data retrieval. On top of this, the \textit{agent layer} orchestrates the end-to-end workflow through coordinated reasoning and execution.

The system employs three specialized agents:

\begin{itemize}[itemsep=0.1cm]
    \item \textbf{Planning Agent} interprets the user query and decomposes it into a sequence of executable steps, determining required data and execution order.
    
    \item \textbf{Data Retrieval Agent} executes these steps by translating requirements into schema-constrained queries and retrieving relevant information from underlying systems.
    
    \item \textbf{Analysis Agent} synthesizes the retrieved data to generate insights and optimization recommendations aligned with user constraints.
\end{itemize}

The agents interact in an iterative loop, allowing the system to refine execution based on intermediate results. This enables adaptive handling of complex workflows that cannot be predefined statically.
Grounding all interactions in a unified schema ensures consistency in query generation and reduces errors arising from schema mismatches, while the separation of concerns across agents enables modularity and extensibility.

%% file: Sections/experiments_evaluation.tex
\section{Experiments and Evaluation}

\subsection{Experimental Setup}

\begin{table*}[t]
\centering
\small
\begin{tabular}{lcccccccc}
\hline
\textbf{Model} &
\textbf{Exec. Time} &
\textbf{Comp. Eff.} &
\textbf{Plan Acc.} &
\textbf{Exec. Acc.} &
\textbf{Task Rate} &
\textbf{Tool Lat.} &
\textbf{Data Acc.} &
\textbf{Rec. Acc.} \\
\hline
gpt-4o & 93 & 6 & \textbf{100\%} & 76\% & \textbf{90\%} & \textbf{1} & \textbf{100\%} & \textbf{100\%} \\
gpt-4o-mini & 93 & 7 & \textbf{100\%} & \textbf{78\%} & 59\% & \textbf{1} & \textbf{100\%} & \textbf{100\%} \\
Granite-8b & 93 & 2 & \textbf{100\%} & 37\% & 28\% & \textbf{1} & 80\% & 60\% \\
mistral-large & 302 & 18 & 60\% & 51\% & 55\% & 9 & 80\% & 80\% \\
llama-405b & 312 & 9 & 35\% & 22\% & 16\% & 5 & 60\% & 60\% \\
\hline
\end{tabular}
\caption{FinOps Agent Performance across LLMs.}
\label{table:eval}
\vspace{-15pt}
\end{table*}

We evaluate the proposed FinOps agent across five state-of-the-art language models, including both proprietary and open-source systems. \textit{Proprietary models:} \texttt{gpt-4o}, \texttt{gpt-4o-mini}, \texttt{mistral-large}. \textit{Open-source models:} \texttt{Granite-3.1-8b}, \texttt{llama-405b}.

All models are evaluated under identical conditions using the same prompts and input queries. Each experiment is repeated across 10 independent runs, and we report averaged results. The temperature is set to 0 to ensure deterministic behavior.

\paragraph{\textit{Ground Truth}} 
We construct ground truth in collaboration with two FinOps subject matter experts (SMEs), consisting of: \textbf{a) Execution Plan:} A reference sequence of steps representing best-practice workflows for budget-constrained infrastructure optimization. This includes data retrieval, analysis, and recommendation stages, and  \textbf{b) Execution Data:} Synthetic datasets emulating real-world signals from infrastructure and financial systems (e.g., resource utilization and cost anomalies), designed to reflect realistic FinOps scenarios.

    

\paragraph{\textit{Unified Data Access}} 
We implement a GraphQL-based federation layer to integrate heterogeneous data sources. The system exposes a unified schema over infrastructure and financial data, and supports natural language to GraphQL (NL2GraphQL) translation. This enables execution across multiple underlying systems.

\subsection{Evaluation Metrics}

We evaluate the system along multiple dimensions to capture both effectiveness and efficiency of agent execution.

\paragraph{\textit{Performance Metrics}}
\begin{itemize}
    \item \textit{Execution Time:} Average runtime per query (in seconds).
    \item \textit{Computational Effort:} Number of ReAct iterations required to complete execution.
\end{itemize}

\paragraph{\textit{Accuracy Metrics}}
\begin{itemize}
    \item \textit{Planning Accuracy:} Fraction of runs where the generated plan matches the reference execution plan.
    
    \item \textit{Execution Accuracy:} Fraction of runs where all planned steps are executed correctly without failure.
    
    \item \textit{Data Accuracy:} Correctness of cross-source data consolidation.
    
    \item \textit{Recommendation Accuracy:} Fraction of runs producing valid optimization outputs.
\end{itemize}

\paragraph{\textit{Interaction Metrics}}
\begin{itemize}
    \item \textit{Tool Recognition Latency:} Number of iterations required for the model to correctly identify and utilize available tools.
    
    \item \textit{Task Completion Rate:} Fraction of required data retrieval tasks successfully executed.
\end{itemize}

These metrics allow us to analyze not only final outcomes but also intermediate stages of the agent pipeline, enabling fine-grained identification of failure modes.

\subsection{Results and Analysis}

Table~\ref{table:eval} summarizes performance across all models. Overall, \texttt{gpt-4o} and \texttt{gpt-4o-mini} consistently outperform other models across most metrics. Both achieve perfect planning accuracy (100\%) and data accuracy (100\%), indicating strong alignment with the structured workflow and reliable cross-source reasoning. They also exhibit minimal tool recognition latency and stable execution times, suggesting effective integration of planning and tool usage.

A key observation across all models is the gap between planning and execution. While several models are able to generate correct execution plans, their ability to faithfully execute these plans is significantly lower. This indicates that high-level reasoning alone is insufficient; translating plans into correct sequences of tool invocations and queries remains a major challenge in agentic systems.

Tool interaction emerges as a critical factor influencing performance. Models that identify and utilize available tools early in the execution process consistently achieve higher execution accuracy and task completion rates. In contrast, delayed tool recognition leads to cascading failures, as seen in \texttt{mistral-large}, which requires multiple iterations before correctly invoking tools and consequently exhibits longer execution times and reduced reliability.

We also observe a clear distinction between proprietary and open-source models. While \texttt{Granite-8b} achieves perfect planning accuracy, it struggles with execution (37\%) and task completion (28\%), highlighting limitations in multi-step reasoning and coordination. \texttt{llama-405b} performs worst overall despite its significantly larger scale, suggesting that model size alone does not guarantee effectiveness in structured workflows requiring tool use and cross-source reasoning.

Another important challenge lies in data integration. Consolidating information across heterogeneous sources proves difficult for several models, with open-source models achieving only 60--80\% accuracy compared to perfect performance by the GPT-4 family. This reinforces the complexity of cross-system reasoning and the importance of structured data access.

Taken together, these results highlight two key insights: (i) effective tool utilization is a primary determinant of success in agentic workflows, and (ii) there exists a persistent gap between planning and execution that limits end-to-end reliability


%% file: Sections/conclusion.tex
\section{Conclusion and Future Work}

In this work, we presented an autonomous FinOps agent designed to support complex cost analysis and optimization workflows in realistic practitioner settings. The system adopts a full-stack approach, spanning task interpretation, multi-step planning, data retrieval over heterogeneous sources via a unified GraphQL interface, cross-source data consolidation, and the generation of actionable optimization recommendations. We introduced a comprehensive evaluation methodology capturing multiple dimensions of agent behavior, including planning accuracy, execution reliability, tool interaction, and efficiency. Our results show that, for advanced language models, the agent can achieve performance comparable to expert-driven FinOps workflows in structured scenarios, while also revealing key limitations such as the gap between planning and execution, the importance of effective tool utilization, and the challenges of integrating data across heterogeneous systems. These findings highlight the role of structured data access in improving robustness and reliability in agentic systems. As future work, we plan to extend the system to support a broader range of FinOps tasks, and develop more robust execution strategies to better bridge the gap between planning and execution in multi-step workflows.
